\documentclass[aps,prl,reprint,groupedaddress,nobibnotes]{revtex4-2}
\usepackage[utf8]{inputenc}
\usepackage{amsmath}
\usepackage{amsthm}
\usepackage{amssymb}
\usepackage{color}
\usepackage{wasysym}
\usepackage[pdfusetitle,
 bookmarks=true,bookmarksnumbered=false,bookmarksopen=false,
 breaklinks=false,pdfborder={0 0 1},backref=false,colorlinks=false]
 {hyperref}

\makeatletter

\newcommand{\lyxmathsym}[1]{\ifmmode\begingroup\def\b@ld{bold}
  \text{\ifx\math@version\b@ld\bfseries\fi#1}\endgroup\else#1\fi}

\theoremstyle{plain}
\newtheorem{thm}{\protect\theoremname}
\theoremstyle{plain}
\newtheorem{lem}[thm]{\protect\lemmaname}
\theoremstyle{plain}
\newtheorem{cor}[thm]{\protect\corollaryname}

\usepackage{graphicx}
\usepackage{bm}

\makeatother

\providecommand{\corollaryname}{Corollary}
\providecommand{\lemmaname}{Lemma}
\providecommand{\theoremname}{Theorem}

\begin{document}
\title{A Cross-Section Continuous Second Law for Dynamical Black Holes in
Effective Field Theory}
\author{Delong Kong}
\email{kongdelong22@mails.ucas.ac.cn}
\affiliation{\textit{School of Physical Sciences, University of Chinese Academy
of Sciences, Beijing 100049, China}}

\author{Yu Tian}
\email{ytian@ucas.ac.cn}
\affiliation{\textit{School of Physical Sciences, University of Chinese Academy
of Sciences, Beijing 100049, China}}

\author{Hongbao Zhang}
\email{hongbaozhang@bnu.edu.cn}
\affiliation{School of Physics and Astronomy, Beijing Normal University, Beijing
100875, China}
\affiliation{Key Laboratory of Multiscale Spin Physics, Ministry of Education,
Beijing Normal University, Beijing 100875, China}
\date{\today}
\begin{abstract}
We construct a quadratic order dynamical correction to the Hollands-Wald-Zhang
(HWZ) entropy for vacuum perturbations in gravitational effective
field theories (EFTs), which is defined order by order in derivatives. For any fixed number of derivatives, the entropy
satisfies the second law of
black hole mechanics between two arbitrary horizon cuts under second order perturbations in the sense
of EFT. Moreover, it is continuous under the continuous deformations of horizon cross-sections.

\end{abstract}
\maketitle
$\textit{Introduction}.$--General relativity is generally considered
as a low energy limit of some unknown UV-complete theory, one candidate
is the framework of effective field theory (EFT), where the Lagrangian
is a formal sum of terms with increasing numbers of derivatives of
the fields, multiplied by suitable powers of some UV length scale
$l$. It is expected that the laws of black hole thermodynamics still
work on such a theory. The entropy of stationary black holes has been
well-established by Wald entropy \cite{Wald:1993nt,Iyer:1994ys}
in general diffeomorphism covariant theory of gravity. However, away
from equilibrium, the definition of black hole entropy is ambiguous
due to the dynamical corrections which vanish in the stationary spacetime.
A central question is whether these ambiguities can be resolved by
imposing appropriate physical and geometric requirements.

Wall established a linearized second law
\cite{Wall:2015raa,Bhattacharyya:2021jhr}, subsequently
extended to quadratic order by Hollands, Kov\'acs, and
Reall (HKR) \cite{Hollands:2022fkn,Davies:2022xdq} and
beyond the perturbative regime by Davies and Reall
\cite{Davies:2023qaa,Davies:2024fut} within gravitational
effective field theory (EFT). However, such prescription
raise an important question concerning the cross-section continuity,
namely, continuity of the entropy under continuous deformations of
horizon cross sections.

An alternative notion of dynamical entropy was introduced by Hollands,
Wald, and Zhang (HWZ) based on local physical process first
law \cite{Hollands:2024vbe,Visser:2024pwz}. Its formulation
as a smooth differential form on the horizon guarantees
cross-section continuity. However,
whether the HWZ entropy admits a general extension satisfying
the second law beyond linear order remains open, despite
progress in some specific theories \cite{Kong:2024sqc}.

In this letter, we extend the HWZ dynamical entropy to second order
vacuum perturbations in the framework of gravitational EFT, satisfying
both second law and cross-section continuity. Similar to HKR's prescription,
our entropy is constructed order by order in derivatives as follows
\begin{equation}
S\left[\mathcal{C}\right]=\int_{\mathcal{C}}\boldsymbol{S}=\int_{\mathcal{C}}\left(\boldsymbol{S}_{\text{HWZ}}-\frac{2\pi}{\kappa}\sum_{m=1}^{M-1}l^{2m}\boldsymbol{c}_{m}\right),
\end{equation}
which is also an integral of a locally and covariantly construed, cross-section
selection independent, smooth differential form on horizon. The balance
law of our entropy between two arbitrary cross sections takes the
form
\begin{align}
\delta^{2}S\left[\mathcal{C}_{2}\right]-\delta^{2}S\left[\mathcal{C}_{1}\right] & \overset{\mathcal{H}}{=}\frac{8\pi}{\kappa}\int_{\mathcal{H}_{12}}\delta\mathcal{K}_{ij}\delta\mathcal{K}^{ij}\boldsymbol{\epsilon}_{\mathcal{H}}+O\left(l^{2M}\right),\nonumber \\
\mathcal{K}_{ij} & \overset{\mathcal{H}}{=}K_{ij}+\sum_{m=1}^{M-1}l^{2m}\mathcal{K}_{ij}^{m}, \label{eq:second law}
\end{align}
which indicates the second law in the sense of EFT, i.e., in an EFT
defined up to $2M$ derivatives, the second law holds only modulo
a correction of the same size as the neglected terms with more than
$2M$ derivatives. 

$\textit{Horizon geometry}.$--We would like to use the fixed nondynamical
background geometric structures $\left(\mathcal{H},\mathcal{B},\xi^{a},N^{a},\kappa\right)$
with a class $\mathcal{P}$ of compatible spacetime metrics as in
Appendix C.1 of \cite{Hollands:2024vbe}. The structure consists
of an $\left(d-1\right)$-dimensional null hypersurface $\mathcal{H}$
with compact cross sections, its null normal $\xi^{a}$ such that
$\xi^{a}\nabla_{a}\xi^{b}\overset{\mathcal{H}}{=}\kappa\xi^{b}$ with
$\kappa$ a positive constant, a preferred cross section $\mathcal{B}$
where $\xi^{a}$ vanishes, and a null vector field $N^{a}$ transverse
to $\mathcal{H}$ such that $\xi^{a}N_{a}\overset{\mathcal{H}}{=}1$.
Without loss of generality, $N^{a},\xi^{a}$ can be extended off of
$\mathcal{H}$ such that
\begin{align}
\nabla_{[a}\xi_{b]}\overset{\mathcal{H}}{=} & 2\kappa N_{[a}\xi_{b]},\quad N^{a}N^{b}\nabla_{a}\xi_{b}\overset{\mathcal{H}}{=}0,\quad\xi^{a}\nabla_{(a}\xi_{b)}\overset{\mathcal{H}}{=}0,\nonumber \\
N^{a}\nabla_{a}N^{b}= & 0,\quad N^{a}\nabla_{a}\left(N^{b}\nabla_{b}\xi_{c}\right)=R_{cbad}N^{b}N^{a}\xi^{d},\nonumber \\
\xi^{a}N_{a}= & 1.
\end{align}

To complete $\xi^{a}$ and $N^{a}$ to a basis of the tangent space
on $\mathcal{H}$, we introduce vectors $s_{i}^{a},i=1,\cdots,d-2$
on $\mathcal{H}$ such that $s_{i}^{a}\xi_{a}=s_{i}^{a}N_{a}\overset{\mathcal{H}}{=}0$
and $h^{ab}:=h^{ij}s_{i}^{a}s_{j}^{b}\overset{\mathcal{H}}{=}g^{ab}-2\xi^{(a}N^{b)}$.
It is useful to define following quantities:
\begin{align}
K_{ij} & =s_{i}^{a}s_{j}^{b}\nabla_{a}\xi_{b},\quad\vartheta=h^{ij}K_{ij},\quad\overline{K}_{ij}=s_{i}^{a}s_{j}^{b}\nabla_{a}N_{b},\nonumber \\
\beta_{i} & =s_{i}^{a}N^{b}\nabla_{a}\xi_{b},\quad\alpha_{i}=s_{i}^{a}\mathcal{L}_{\xi}N_{a},\nonumber \\
\Omega_{ij} & =\xi^{a}s_{j}^{b}\nabla_{a}\left(s_{i}\right)_{b},\quad\Phi_{ij;k}=s_{k}^{a}s_{j}^{b}\nabla_{a}\left(s_{i}\right)_{b},\label{eq:quantities}
\end{align}
and the derivatives keeping the spin weight under local rotation of
$\left\{ s_{i}^{a}\right\} $:
\begin{align}
\text{\thorn}T_{i_{1}\cdots i_{s}} & =\mathcal{L}_{\xi}T_{i_{1}\cdots i_{s}}-\sum_{r=1}^{s}h^{jk}\Omega_{i_{r}j}T_{i_{1}\cdots k\cdots i_{s}},\nonumber \\
\eth_{j}T_{i_{1}\cdots i_{s}} & =s_{j}^{a}\nabla_{a}T_{i_{1}\cdots i_{s}}-\sum_{r=1}^{s}h^{kl}\Phi_{i_{r}k;j}T_{i_{1}\cdots l\cdots i_{s}}.\label{eq:derivatives}
\end{align}
A quantity that transforms as $X\mapsto a^{w}X$ under scaling $\xi\mapsto a\xi$,
$N\mapsto a^{-1}N$ with constant $a$ is said to have ``boost weight''
$w$, $\left(\kappa,K_{ij},\overline{K}_{ij},\beta_{i},\alpha_{i},\Omega_{ij},\Phi_{ij,k}\right)$
have $w=\left(1,1,-1,0,0,1,0\right)$, and for a smooth tensor $T_{a\cdots b}$
locally and covariantly constructed out of the metric, the Riemann
curvatures, and the spacetime derivatives of Riemann curvatures, the
boost weight of its component $T_{\xi\cdots\xi N\cdots Ni_{1}\cdots i_{s}}$
is $w=\#\xi-\#N$. 

Consider now a 1-parameter vacuum family of metrics $g\left(\epsilon\right)$
compatible with our fixed background structure, where for $\epsilon=0$
it represents a stationary background with $\mathcal{H}$ the Killing
horizon, $\xi$ the Killing vector, and the quantities $K_{ij},\beta_{i},\alpha_{i}$
vanish on horizon; for $\epsilon\neq0$ it represents a dynamical
situation which ``settles down'' at late time to a stationary solution.
As argued in \cite{Hollands:2024vbe}, the smoothness at the bifurcate
Killing horizon implies that the tensor component $T_{\xi\cdots\xi N\cdots Ni_{1}\cdots i_{s}}\overset{\mathcal{H}}{=}0$
with positive boost weight $w$ vanishes on stationary background.
We focus on the second order dynamical perturbations around stationary
background, i.e., for small $\epsilon$, $g\left(\epsilon\right)=g\left(0\right)+\epsilon\delta g+\frac{1}{2}\epsilon^{2}\delta^{2}g_{ab}+O\left(\epsilon^{3}\right)$.

$\textit{Curvature reduction}.$--Let $\delta\mathcal{K}$ consists
of local linear tensor components in $\mathcal{H}$-tangential derivatives
of $\delta K_{ij}$, including $\delta K_{ij}$ itself, with stationary
background coefficients. Write $\mathcal{E}_{ab}=R_{ab}-\frac{2\Lambda}{d-2}g_{ab}$
and denote $\mathcal{E}_{+}$ as the set of the first order variation
of the positive boost weight components of tensors $\nabla_{a_{1}}\cdots\nabla_{a_{s}}\mathcal{E}_{bc}$
with stationary background coefficients. Then we have the following
lemma.
\begin{lem}
\label{lem:1}For a tensor $T^{s}=\nabla_{a_{1}}\cdots\nabla_{a_{s}}R_{abcd}$,
the first order variation of its positive boost weight component $\delta T_{\left(w>0\right)}^{s}$
satisfies
\begin{equation}
\delta T_{\left(w>0\right)}^{s}\overset{\mathcal{H}}{=}\delta\mathcal{K}+\mathcal{E}_{+},
\end{equation}
on the horizon $\mathcal{H}$.
\end{lem}

The proof of this lemma is given in Appendix \ref{sec:Proof-of-Lemma}
by induction on the number of derivatives. With this lemma, we have
an important corollary immediately.
\begin{cor}
\label{cor:2}Consider a smooth tensor $T_{a\cdots b}$ locally and
covariantly constructed out of the metric, the Riemann curvatures,
and the spacetime derivatives of Riemann curvatures, the first order
variation of its component with positive boost weight takes the form
\begin{equation}
\delta T_{\left(w>0\right)}\overset{\mathcal{H}}{=}\delta\mathcal{K}+\mathcal{E}_{+}.\label{eq:general=000020positive=000020weight}
\end{equation}
\end{cor}

\begin{proof}
As we have chosen a non-dynamical background structure, which does not
vary under perturbations, so that 
\begin{align}
\delta T_{\left(w>0\right)} & \overset{\mathcal{H}}{=}\left(\delta T\right)_{\left(w>0\right)}\nonumber \\
 & \overset{\mathcal{H}}{=}\sum_{s,w^\prime\geq0}\left(\frac{\partial T}{\partial\left(\nabla^{s}\text{Riem}\right)}\right)_{\left(-w^\prime\right)}\delta\left(\nabla^{s}\text{Riem}\right)_{\left(w+w^\prime\right)}\nonumber\\
 & \overset{\mathcal{H}}{=}\delta\mathcal{K}+\mathcal{E}_+,
\end{align}
where the last equality follows from Lemma \ref{lem:1}.
\end{proof}
$\textit{Gravitational EFT}.$--We consider pure gravity in an effective
field theory in $d$-dimensional spacetime with Lagrangian scalar
\begin{equation}
L=-2\Lambda+R+l^{2}L_{4}+l^{4}L_{6}+\cdots,
\end{equation}
where each $L_{2k}\left(g_{ab},R_{abcd}\right)$ is a smooth algebraic
functions of curvature \footnote{Our prescription can, in fact, be generalized to gravitational EFTs involving covariant derivatives of the Riemann tensor, provided that certain additional manipulations are performed. We defer a detailed treatment to a forthcoming paper.}. For simplicity, we assume that either $d$
is even, or the theory has parity symmetry if $d$ is odd \cite{Hollands:2022fkn},
so that only terms with even number of derivatives can occur. We assume
that we know EFT only up to the terms with $2M$ derivatives. The
equation of motion takes form (for simplicity, we ignore the length/time
scales $L$ whose power can be reinstated by dimensional analysis)
\begin{equation}
E_{ab}=G_{ab}+\Lambda g_{ab}+\sum_{m=1}^{M-1}l^{2m}H_{ab}^{\left(m\right)}=O\left(l^{2M}\right),\label{eq:EOM}
\end{equation}
 where 
\begin{equation}
H_{\left(m\right)}^{ab}=-\frac{1}{2}g^{ab}L_{2m+2}+\frac{\partial L_{2m+2}}{\partial R_{acde}}R_{\ cde}^{b}-2\nabla_{c}\nabla_{d}\frac{\partial L_{2m+2}}{\partial R_{acdb}},\label{eq:higher=000020EOM}
\end{equation}
and the RHS is the corrections from the unknown terms with $2M+2$
or more derivatives.

We now use the equation of motion by taking the derivatives on it,
which implies that
\begin{align}
\nabla^{s}\mathcal{E}_{ab} & =-\sum_{m=1}^{M-1}l^{2m}\nabla^{s}\hat{H}_{ab}^{\left(m\right)}+O\left(l^{2M}\right),\nonumber \\
\hat{H}_{ab} & =H_{ab}-\frac{g^{cd}H_{cd}}{d-2}g_{ab}.
\end{align}
According to Eq. \eqref{eq:higher=000020EOM} and Corollary \ref{cor:2},
for general element $\delta\left(\nabla^{s}\mathcal{E}_{ab}\right)_{\left(w>0\right)}\in\mathcal{E}_{+}$,
\begin{align}
\delta\left(\nabla^{s}\mathcal{E}_{ab}\right)_{\left(w>0\right)} & =-\sum_{m=1}^{M-1}l^{2m}\delta\left(\nabla^{s}\hat{H}_{ab}^{\left(m\right)}\right)_{\left(w>0\right)}+O\left(l^{2M}\right)\nonumber \\
 & \overset{\mathcal{H}}{=}\sum_{m=1}^{M-1}l^{2m}\left(\delta\mathcal{K}+\mathcal{E}_{+}\right)_{m}+O\left(l^{2M}\right).\label{eq:iteration}
\end{align}
By iterating above manipulation repeatedly on terms belong to $\mathcal{E}_{+}$,
we find that
\begin{equation}
\delta\left(\nabla^{s}\mathcal{E}_{ab}\right)_{\left(w>0\right)}\overset{\mathcal{H}}{=}\sum_{m=1}^{M-1}l^{2m}\delta\mathcal{K}_{m}+O\left(l^{2M}\right).
\end{equation}
So we have a stronger corollary in the case of gravitational EFT.
\begin{cor}
\label{cor:3}With the assumption of Corollary \ref{cor:2}, if we
further consider the on-shell gravitational EFT with finite truncation
at $2M$ derivatives, then we have $\delta T_{\left(w>0\right)}\overset{\mathcal{H}}{=}\delta\mathcal{K}+O\left(l^{2M}\right)$.
\end{cor}

$\textit{Quadratic flux}.$--For a diffeomorphism invariant theory,
HWZ defined a dynamical entropy \cite{Hollands:2024vbe}
\begin{equation}
S_{\text{HWZ}}\left[\mathcal{C}\right]=\int_{\mathcal{C}}\boldsymbol{S}_{\text{HWZ}}=\frac{2\pi}{\kappa}\int_{\mathcal{C}}\left(\boldsymbol{Q}_{\xi}-\iota_{\xi}\boldsymbol{B}_{\mathcal{H}}\right),
\end{equation}
valid to first order perturbation off of a stationary background,
where $\boldsymbol{Q}_{\xi}$ is the Noether charge associated with
$\xi^{a}$, and $\delta\boldsymbol{B}_{\mathcal{H}}$ equals the pullback
of symplectic potential $\underline{\boldsymbol{\theta}}\left(g;\delta g\right)$
on $\mathcal{H}$. With HWZ entropy, we can rewrite the off-shell
Noether identity on horizon as \cite{Hollands:2024vbe,Iyer:1995kg}
\begin{equation}
\boldsymbol{\mathcal{R}}=\frac{\kappa}{2\pi}d\boldsymbol{S}_{\text{HWZ}}+\xi^{a}\boldsymbol{C}_{a}\overset{\mathcal{H}}{=}\underline{\boldsymbol{\theta}}\left(g;\mathcal{L}_{\xi}g\right)-\mathcal{L}_{\xi}\boldsymbol{B}_{\mathcal{H}},\label{eq:def=000020residue}
\end{equation}
where both $\boldsymbol{\mathcal{R}}$ on stationary background and its first order variation
vanish. For Einstein gravity $L=R$, one has \cite{Kong:2024sqc}
\begin{equation}
\frac{1}{4}\delta^{2}\boldsymbol{\mathcal{R}}_{\text{GR}}\overset{\mathcal{H}}{=}\boldsymbol{\epsilon}_{\mathcal{H}}\left[\delta K_{ij}\delta K^{ij}-\left(\delta\vartheta\right)^{2}\right].
\end{equation}
More generally, let $P^{abcd}=\frac{\partial L}{\partial R_{abcd}}$,
a direct calculation of the second order perturbation of $\boldsymbol{\mathcal{R}}$
gives 
\begin{equation}
\delta^{2}\boldsymbol{\mathcal{R}}\overset{\mathcal{H}}{=}d\delta^{2}\boldsymbol{a}-8\boldsymbol{\epsilon}_{\mathcal{H}}\left(\delta^{2}\mathcal{R}_{1}+\delta^{2}\mathcal{R}_{2}+\delta^{2}\mathcal{R}_{3}\right),
\end{equation}
where
\begin{align}
\delta^{2}\mathcal{R}_{1}\overset{\mathcal{H}}{=} & 2h^{ij}\delta P_{\xi N\xi i}\delta\left(\text{\thorn}\beta_{j}+\kappa\alpha_{j}\right),\nonumber \\
\delta^{2}\mathcal{R}_{2}\overset{\mathcal{H}}{=} & \mathcal{M}_{ij}^{kl}\delta K_{kl}\left(\text{\thorn}+\kappa\right)\delta T^{\left(ij\right)},\nonumber \\
\delta^{2}\mathcal{R}_{3}\overset{\mathcal{H}}{=} & \delta P_{\xi}^{\ ijk}\eth_{k}\delta K_{ij}+P_{\xi ijN}\left(\delta K^{ik}\delta K_{k}^{j}-\delta\vartheta\delta K^{ij}\right)\nonumber \\
 & -\delta\left[\xi^{a}s_{i}^{b}s_{j}^{c}\left(\nabla^{d}P_{abcd}+N^{d}\xi^{e}\nabla_{e}P_{abcd}\right)\right]\delta K^{ij},\nonumber \\
\boldsymbol{a}\overset{\mathcal{H}}{=} & 4\left(2P_{\xi N\xi i}\beta^{i}+\mathcal{M}_{ij}^{kl}K_{kl}T^{\left(ij\right)}\right)\iota_{\xi}\boldsymbol{\epsilon}_{\mathcal{H}}\nonumber \\
 & +4P_{\ \xi j\xi}^{i}\beta^{j}\iota_{s_{i}}\boldsymbol{\epsilon}_{\mathcal{H}},
\end{align}
with
\begin{align}
\delta P_{\xi i\xi j}\overset{\mathcal{H}}{=} & \mathcal{M}_{ij}^{kl}\delta R_{\xi k\xi l},\nonumber \\
T_{\left(ij\right)}= & \eth_{(i}\beta_{j)}+\kappa\overline{K}_{\left(ij\right)}-R_{\xi\left(ij\right)N}.
\end{align}
The $\left(d-2\right)$-form $\boldsymbol{a}$ has the structure $f\iota_{\xi}\boldsymbol{\epsilon}_{\mathcal{H}}+y^{i}\iota_{s_{i}}\boldsymbol{\epsilon}_{\mathcal{H}}$,
with $f$, $y^{i}$ on stationary background, and their first order variations vanishing on horizon.
By using the expressions of $R_{\xi N\xi i},R_{\xi iNj}$ (see Appendix
\ref{sec:app=000020a}), it can be shown that
\begin{align}
\delta\left(\text{\thorn}\beta_{i}+\kappa\alpha_{i}\right)\overset{\mathcal{H}}{=} & \eth_{i}\delta\vartheta-\eth^{j}\delta K_{ij}+\delta R_{\xi i},\nonumber \\
\left(\text{\thorn}+\kappa\right)\delta T_{ij}\overset{\mathcal{H}}{=} & \eth_{(i}\delta\left(\text{\thorn}\beta_{j)}+\kappa\alpha_{j)}\right)\nonumber \\
 & -\kappa \overline{K}_{k(i}\delta K_{j)}^{k}-\delta\left(\text{\thorn}R_{\xi\left(ij\right)N}\right).
\end{align}
Thus according to Corollary \ref{cor:3}, we have that 
\begin{align}
\delta^{2}\boldsymbol{\mathcal{R}}\overset{\mathcal{H}}{=} & d\delta^{2}\boldsymbol{a}+\delta^{2}\boldsymbol{\mathcal{R}}_{\text{GR}}\nonumber \\
 & +\boldsymbol{\epsilon}_{\mathcal{H}}\sum_{m=1}^{M-1}l^{2m}C_{IJ,uv}^{m}\left(\eth_{I}\text{\thorn}^{u}\delta K\right)\left(\eth_{J}\text{\thorn}^{v}\delta K\right)\nonumber \\
 & +O\left(l^{2M}\right),\label{eq:second=000020order=000020residue}
\end{align}
where $\eth_{I}=\eth_{i_{1}}\cdots\eth_{i_{s}}$ for $I=\left(i_{1},\cdots,i_{s}\right)$.

According to the Eqs. (118) and (139) of \cite{Hollands:2024vbe},
one can find that \footnote{Here we have used the unit $16\pi G=1$.}
\begin{align}
\delta E_{\xi\xi}\overset{\mathcal{H}}{=} & -\left(\text{\thorn}-\kappa\right)\delta P\left(g,\xi;\mathcal{L}_{\xi}g\right),\nonumber \\
\delta P\left(g,\xi;\mathcal{L}_{\xi}g\right)\overset{\mathcal{H}}{=} & \delta\vartheta+\delta\Theta,\quad\delta\Theta=\sum_{m=1}^{M-1}l^{2m}\delta\Theta_{m}.
\end{align}
As we assume that all perturbations ``settle down'' at late time
to stationary situation, then the vacuum equation of motion gives
that $\delta\vartheta\overset{\mathcal{H}}{=}-\delta\Theta+O\left(l^{2M}\right)$.
Furthermore, Appendix \ref{sec:appendix=000020c} expresses that $\delta\Theta$
is locally constructed linearly in $\delta K_{ij}$ and its $\mathcal{H}$-tangential
derivatives, so substituting this into Eq. \eqref{eq:second=000020order=000020residue}
gives
\begin{align}
\delta^{2}\boldsymbol{\mathcal{R}}\overset{\mathcal{H}}{=} & d\delta^{2}\boldsymbol{a}+4\boldsymbol{\epsilon}_{\mathcal{H}}\delta K_{ij}\delta K^{ij}+\sum_{m=1}^{M-1}l^{2m}\delta^{2}\boldsymbol{\mathcal{R}}_{m}+O\left(l^{2M}\right),\nonumber \\
\delta^{2}\boldsymbol{\mathcal{R}}_{m}\overset{\mathcal{H}}{=} & \boldsymbol{\epsilon}_{\mathcal{H}}\sum_{I,J;u,v}C_{IJ,uv}^{m}\left(\eth_{I}\text{\thorn}^{u}\delta K\right)\left(\eth_{J}\text{\thorn}^{v}\delta K\right).
\end{align}
Next we first move over the $\eth_{I}$ derivatives in the first factor
of each term in the sum using the product rule, this will produce
some exact forms like $d\left(y_{m}^{i}\iota_{s_{i}}\boldsymbol{\epsilon}_{\mathcal{H}}\right)$.
Secondly we move over the $\text{\thorn}^{u}$ derivatives in the
first factor of each term in the sum, this will produce some exact
forms like $d\left(f_{m}\iota_{\xi}\boldsymbol{\epsilon}_{\mathcal{H}}\right)$.
Repeating these procedure until we have manipulated $\delta^{2}\boldsymbol{\mathcal{R}}_{m}$
into the form
\begin{equation}
\delta^{2}\boldsymbol{\mathcal{R}}_{m}\overset{\mathcal{H}}{=}d\delta^{2}\left(f_{m}\iota_{\xi}\boldsymbol{\epsilon}_{\mathcal{H}}+y_{m}^{i}\iota_{s_{i}}\boldsymbol{\epsilon}_{\mathcal{H}}\right)+\boldsymbol{\epsilon}_{\mathcal{H}}\delta K_{ij}\delta\mathcal{K}_{m}^{ij},\label{eq:desired=000020form}
\end{equation}
where $\delta\mathcal{K}_{m}^{ij}$ are terms locally constructed
that linear in $\delta K_{ij}$ and its tangential derivatives with
stationary background coefficient. Now with the desired form we can
complete the square through each order of $l$ until all terms have
been dealt with up to $O\left(l^{2M}\right)$:
\begin{align}
\delta^{2}\boldsymbol{\mathcal{R}}\overset{\mathcal{H}}{=} & 4\boldsymbol{\epsilon}_{\mathcal{H}}\left(\delta K_{ij}+\sum_{m=1}^{M-1}l^{2m}\delta\mathcal{K}_{ij}^{m}\right)\left(\delta K^{ij}+\sum_{m=1}^{M-1}l^{2m}\delta\mathcal{K}_{m}^{ij}\right)\nonumber \\
 & +d\delta^{2}\left(\sum_{m=1}^{M-1}l^{2m}\boldsymbol{c}_{m}\right)+O\left(l^{2M}\right).
\end{align}

$\textit{Entropy on arbitrary cuts}.$--The second order extension
of HWZ entropy on a cross section $\mathcal{C}$ is defined as
\begin{align}
S\left[\mathcal{C}\right] & =\int_{\mathcal{C}}\boldsymbol{S},\nonumber \\
\boldsymbol{S} & =\boldsymbol{S}_{\text{HWZ}}+\boldsymbol{c}=\boldsymbol{S}_{\text{HWZ}}-\frac{2\pi}{\kappa}\sum_{m=1}^{M-1}l^{2m}\boldsymbol{c}_{m},\nonumber \\
\boldsymbol{c}_{m} & \overset{\mathcal{H}}{=}F_{m}\iota_{\xi}\boldsymbol{\epsilon}_{\mathcal{H}}+Y_{m}^{i}\iota_{s_{i}}\boldsymbol{\epsilon}_{\mathcal{H}}.\label{eq:def=000020entropy}
\end{align}
The correction term 
\begin{equation}
\boldsymbol{c}=-\frac{2\pi}{\kappa}\sum_{m=1}^{M-1}l^{2m}\boldsymbol{c}_{m}=\frac{2\pi}{\kappa}\left(F\iota_{\xi}\boldsymbol{\epsilon}_{\mathcal{H}}+Y^{i}\iota_{s_{i}}\boldsymbol{\epsilon}_{\mathcal{H}}\right),
\end{equation}
is a local $\left(n-2\right)$-form which starts at second order perturbation.
For the vacuum equation of motion $\delta^{2}E_{\xi\xi}=O\left(l^{2M}\right)$,
combining our definition Eq. \eqref{eq:def=000020entropy} and Eq.
\eqref{eq:def=000020residue}, the integral between two arbitrary
cross sections $\mathcal{C}_{1},\mathcal{C}_{2}$ is given by Eq. \eqref{eq:second law}, which establishes the second law in the sense of EFT by taking
$\mathcal{C}_{2}$ to the future of $\mathcal{C}_{1}$.

The horizontal part $\boldsymbol{c}_{Y}=\frac{2\pi}{\kappa}Y^{i}\iota_{s_{i}}\boldsymbol{\epsilon}_{\mathcal{H}}$
of our entropy matters at the cross sections. For illustration, choose an adapted coordinate for which $\xi=\partial_{v}$,
$s_{i}=\partial_{x^{i}}$, $\boldsymbol{\epsilon}_{\mathcal{H}}=dv\wedge\boldsymbol{\epsilon}_{\mathcal{C}}$,
and $\boldsymbol{\epsilon}_{\mathcal{C}}=\sqrt{h}dx^{1}\wedge\cdots\wedge dx^{d-2}$ \footnote{Generally such an adapted coordinate does not exist as $s_i$ is usually a linear combination of $\partial_v$ and $\partial_i$. Here we just use this special coordinate for simplicity to illustrate how the horizontal part contributes to the entropy, and how cross-section continuity holds.}.
Then for a cross section $\mathcal{C}_{V}$ localized at $v=V\left(x\right)$,
the correction of HWZ entropy is given by
\begin{align}
S_{c}\left[\mathcal{C}_{V}\right] & =\int_{\mathcal{C}_{V}}\boldsymbol{c}=\frac{2\pi}{\kappa}\int_{\mathcal{C}_{V}}\left(F\boldsymbol{\epsilon}_{\mathcal{C}}-Y^{i}dV\wedge\iota_{s_{i}}\boldsymbol{\epsilon}_{\mathcal{C}}\right)\nonumber \\
 & =\frac{2\pi}{\kappa}\int_{\mathcal{C}}d^{d-2}x\sqrt{h\left(V,x\right)}\left(F-Y^{i}\partial_{i}V\right),\label{eq:example}
\end{align}
so we see that the contribution from $\boldsymbol{c}_{Y}$ vanishes
for cross section localized at constant $v$, however, for non-constant
$v$, like $\mathcal{C}_{V}$, it actually contributes our entropy,
even if $\mathcal{C}_{V}$ is a compact cross section. In fact, it is precisely that this horizontal part allows us to establish the second law between arbitrary cross-sections.

Since our entropy is the integral of a smooth, locally and covariantly
constructed differential form on the horizon, independently of the
choice of cross section on which it is evaluated, so it is cross-section
continuous, even if there is $\partial_{i}V$ term occurs in above
example. To see this more clearly, on above adapted coordinate (for
compactness denote $F$ by $Y^{v}$, and let $\mu=1,\cdots,d-2,v$
be the index on horizon)
\begin{equation}
d\boldsymbol{c}\overset{\mathcal{H}}{=}\frac{2\pi}{\kappa}\frac{1}{\sqrt{h}}\partial_{\mu}\left(\sqrt{h}Y^{\mu}\right)\boldsymbol{\epsilon}_{\mathcal{H}},
\end{equation}
consider two cuts $v=V\left(x\right)$ and $v=V^{\prime}\left(x\right)$,
then
\begin{equation}
S_{c}\left[\mathcal{C}_{V^{\prime}}\right]-S_{c}\left[\mathcal{C}_{V}\right]=\frac{2\pi}{\kappa}\int d^{d-2}x\int_{V\left(x\right)}^{V^{\prime}\left(x\right)}dv\partial_{\mu}\left(\sqrt{h}Y^{\mu}\right),
\end{equation}
where $V\left(x\right)$ and $V^{\prime}\left(x\right)$ only occur
in the lower and upper limits of the integral. Since the cross section
is compact, so that there is some constant $C$ such that
\begin{equation}
\lvert S_{c}\left[\mathcal{C}_{V}\right]-S_{c}\left[\mathcal{C}_{V^{\prime}}\right]\rvert\leq C\lVert V-V^{\prime}\rVert_{\infty},
\end{equation}
whence even if the angular derivatives $\partial_{i}\left(V-V^{\prime}\right)$
is extremely large, as well as two cuts are arbitrarily close to each
other, i.e., $\lVert V-V^{\prime}\rVert_{\infty}$ arbitrarily small,
then $S_{c}\left[\mathcal{C}_{V^{\prime}}\right]$ will also close
to $S_{c}\left[\mathcal{C}_{V}\right]$, which illustrates the cross
section continuity.

$\textit{Independent of }N^a.$--Our entropy is independent of the choice of $N^a$ through quadratic order, provided that the choices coincide on the stationary background. Indeed, the residual diffeomorphisms discussed in Appendix C.2 of \cite{Hollands:2024vbe}, which fix the horizon pointwise and reduce to the identity on the stationary background, preserve both $\delta K_{ij}$ and all background coefficients entering $\delta\mathcal{K}_{ij}$. The balance law therefore implies that the resulting entropy shift is independent of the cross section up to $O(\ell^{2M})$. By locality, the transformation can be smoothly switched off near a later cross section without affecting the entropy shift on the original one. Thus the shift vanishes to the retained EFT order.

$\textit{Acknowledgments}.$--This work is partially supported by the National Natural Science Foundation of China with Grant Nos. 12361141825, 12375058, and 12575047.

\bibliographystyle{apsrev4-2}
\bibliography{references}

\appendix

\section{Curvature Components in Fixed Geometric Structure}\label{sec:app=000020a}

Below we provide some expressions for the curvature components in
the nondynamical background structure. With the quantities and derivatives
defined in Eqs. \eqref{eq:quantities} and \eqref{eq:derivatives},
some useful components of the Riemann tensor are as follows
\begin{align}
R_{\xi i\xi j}\overset{\mathcal{H}}{=} & -\text{\thorn}K_{ij}+\kappa K_{ij}-K_{jk}K_{i}^{k},\nonumber \\
R_{\xi ijk}\overset{\mathcal{H}}{=} & -\left(\eth_{j}-\beta_{j}\right)K_{ki}+\left(\eth_{k}-\beta_{k}\right)K_{ji},\nonumber \\
R_{\xi N\xi i}\overset{\mathcal{H}}{=} & -\left(\text{\thorn}\beta_{i}+\kappa\alpha_{i}\right)+K_{ij}\left(\alpha^{j}-2\beta^{j}\right),\nonumber \\
R_{N\xi ij}\overset{\mathcal{H}}{=} & 2\eth_{[i}\beta_{j]}+2K_{[i}^{k}\overline{K}_{j]k}+2\kappa\overline{K}_{\left[ij\right]},\nonumber \\
R_{\xi iNj}\overset{\mathcal{H}}{=} & -\left(\text{\thorn}+\kappa\right)\overline{K}_{ij}+\eth_{i}\left(\alpha_{j}-\beta_{j}\right)\nonumber \\
 & -\left(\alpha_{i}-\beta_{i}\right)\left(\alpha_{j}-\beta_{j}\right)-K_{i}^{k}\overline{K}_{kj},\nonumber \\
R_{Nijk}\overset{\mathcal{H}}{=} & \left(\eth_{k}+\beta_{k}\right)\overline{K}_{ji}-\left(\eth_{j}+\beta_{j}\right)\overline{K}_{ki}\nonumber \\
 & -2\overline{K}_{\left[jk\right]}\left(\alpha_{i}-\beta_{i}\right).\label{eq:Curvature}
\end{align}

\section{Proof of Lemma \ref{lem:1}}\label{sec:Proof-of-Lemma}
\begin{proof}
We will make an inductive argument on the number of $s$ of spacetime
derivatives. For $s=0$, the independent positive weight components
of $R_{abcd}$, as shown in Appendix \eqref{sec:app=000020a}, are
\begin{align}
\delta R_{\xi i\xi j}\overset{\mathcal{H}}{=} & -\left(\text{\thorn}-\kappa\right)\delta K_{ij},\nonumber \\
\delta R_{\xi ijk}\overset{\mathcal{H}}{=} & \eth_{k}\delta K_{ij}-\eth_{j}\delta K_{ik},\nonumber \\
\delta R_{\xi N\xi i}\overset{\mathcal{H}}{=} & \eth^{j}\delta K_{ij}-\eth_{i}\delta\vartheta-\delta R_{\xi i}.
\end{align}
Now suppose that the assertion holds below $s$. Note that commuting
spacetime derivatives will produce the production of $T^{u}=\nabla^{u}\text{Riem}$
and $T^{v}=\nabla^{v}\text{Riem}$ with $u+v=s-2$, so variations
of their positive weight components obey the induction hypothesis,
and we can commute and symmetrize derivatives freely without writing
out these terms explicitly. There are four possible cases, which we
will consider separately:

$\textit{Case (i):}$ There is at least one contraction of $s_{i}^{a}$
with a derivative index.

$\textit{Case (ii):}$ There are no contractions of $s_{i}^{a}$ with
derivative indices. However, there are both contractions of $\xi^{a}$
and $N^{a}$ with derivative indices.

$\textit{Case (iii):}$ There are only contractions of $\xi^{a}$
with derivative indices.

$\textit{Case (iv):}$ There are only contractions of $N^{a}$ with
derivative indices.

Case (i) is the most straightforward to analyze. Since
\begin{align}
s_{i}^{a}\nabla_{a}\xi^{b}\overset{\mathcal{H}}{=} & K_{i}^{j}s_{j}^{b}+\beta_{i}\xi^{b},\nonumber \\
s_{i}^{a}\nabla_{a}N^{b}\overset{\mathcal{H}}{=} & \overline{K}_{i}^{\ j}s_{j}^{b}-\beta_{i}N^{b},\nonumber \\
s_{i}^{a}\nabla_{a}s_{j}^{b}\overset{\mathcal{H}}{=} & \Phi_{j\ ;i}^{\ k}s_{k}^{b}-K_{ij}N^{b}-\overline{K}_{ij}\xi^{b},
\end{align}
then commuting the derivative contracting with $s_{i}^{a}$ to the
outermost, and moving other vectors which contract with other indices
to its inside, will leave a term $\eth_{i}T_{\left(w\right)}^{s-1}$
with the same weight $w$ component inside the derivative, and other
terms of types $KT_{\left(w-1\right)}^{s-1}$, $\overline{K}T_{\left(w+1\right)}^{s-1}$,
and $\beta T_{\left(w\right)}^{s-1}$. The nonzero variations of these
terms are of types $\eth_{i}\delta T_{\left(w\right)}^{s-1}$, $T_{\left(w-1\right)}\delta K$,
and $\overline{K}\delta T_{\left(w+1\right)}^{s-1}$, which are the
required forms by our inductive hypothesis.

For the case (ii), commuting both derivatives contracting with $\xi^{a}$
and $N^{b}$ respectively to the innermost and symmetrizing them,
then by using $g^{ab}-h^{ij}s_{i}^{a}s_{j}^{b}\overset{\mathcal{H}}{=}2\xi^{(a}N^{b)}$,
we will get one term which belongs to case (i), and the other term
of form $T^{s}=\nabla^{s-2}\square\text{Riem}$, which can be converted
to term $\nabla^{s-2}\nabla^{2}\text{Ric}$ plus term $\nabla^{s-2}\left(\text{Riem}\cdot\text{Riem}\right)$
according to Bianchi identity and $\nabla_{a}R_{\ bcd}^{a}=2\nabla_{[c}R_{d]b}$.
After taking the variation of the positive weight component, the Ricci
curvature term belongs to $\mathcal{E}_{+}$, while the quadratic
Riemann curvature term is handled using our inductive hypothesis due
to the lower number of derivatives.

For the case (iii), since
\begin{align}
\xi^{a}\nabla_{a}N^{b}\overset{\mathcal{H}}{=} & -\kappa N^{b}+\left(\alpha^{i}-\beta^{i}\right)s_{i}^{b},\nonumber \\
\xi^{a}\nabla_{a}s_{i}^{b}\overset{\mathcal{H}}{=} & \Omega_{i}^{\ j}s_{j}^{b}-\left(\alpha^{i}-\beta^{i}\right)\xi^{b},
\end{align}
then after moving all other vectors to the inside of the outermost
$\xi$ derivative, the resulting terms are of types $\left(\text{\thorn}-\left(w-1\right)\kappa\right)T_{\left(w-1\right)}^{s-1}$
and $\left(\alpha-\beta\right)T_{w}^{s-1}$, where only the first
term survives after taking the first order variation. If $w-1>0$,
then the inductive hypothesis implies the required form. So there
are still three critical cases with $w=1$ need to be argued:

(a) If $s=1$, the first kind of term is $s_{i}^{a}s_{j}^{b}\xi^{e}\nabla_{e}R_{abcd}$,
with $c,d$ indices contracting with zero boost weight combination
of vectors, then the Bianchi identity gives that
\begin{equation}
s_{i}^{a}s_{j}^{b}\xi^{e}\nabla_{e}R_{abcd}=\xi^{a}s_{j}^{b}s_{i}^{e}\nabla_{e}R_{abcd}-\xi^{a}s_{i}^{b}s_{j}^{e}\nabla_{e}R_{abcd},
\end{equation}
where both terms on right hand side are belong to case (i). The second
kind is $\xi^{a}s_{i}^{b}s_{j}^{c}N^{d}\xi^{e}\nabla_{e}R_{abcd}$,
its $\left(i,j\right)$-symmetry part gives
\begin{align}
\xi^{a}s_{(i}^{b}s_{j)}^{c}N^{d}\xi^{e}\nabla_{e}R_{abcd}\overset{\mathcal{H}}{=} & -\frac{1}{2}s_{i}^{b}s_{j}^{c}\xi^{a}\nabla_{a}R_{bc}\nonumber \\
 & -\frac{1}{2}h^{ad}s_{i}^{b}s_{j}^{c}\xi^{e}\nabla_{e}R_{abcd},
\end{align}
where first term on right hand side belongs to $\mathcal{E}_{+}$
and the second term is of first kind; and its antisymmetry part
\begin{equation}
\xi^{a}s_{[i}^{b}s_{j]}^{c}N^{d}\xi^{e}\nabla_{e}R_{abcd}=-\frac{1}{2}\xi^{c}N^{d}s_{i}^{a}s_{j}^{b}\xi^{e}\nabla_{e}R_{abcd},
\end{equation}
is also of first kind. The third kind of term is
\begin{align}
\xi^{a}N^{b}\xi^{c}N^{d}\xi^{e}\nabla_{e}R_{abcd}\overset{\mathcal{H}}{=} & -\xi^{b}N^{c}\xi^{a}\nabla_{a}R_{bc}\nonumber \\
 & -\xi^{a}h^{bc}N^{d}\xi^{e}\nabla_{e}R_{abcd},
\end{align}
where the first term on right hand side belongs to $\mathcal{E}_{+}$
and the second term has been argued above in second kind.

(b) If $s=2$, the possible terms are 
\begin{align*}
B_{1} & =s_{i}^{a}s_{j}^{b}s_{k}^{c}N^{d}\xi^{e}\xi^{f}\nabla_{e}\nabla_{f}R_{abcd},\\
B_{2} & =s_{i}^{a}N^{b}\xi^{c}N^{d}\xi^{e}\xi^{f}\nabla_{e}\nabla_{f}R_{abcd}.
\end{align*}
The analysis of these terms is similar to the analysis of first kind
term in (a), by using Bianchi identity on $f,a,b$ indices, the first
term is converted to the case (i), while the second term is converted
to summation of terms of case (i) and case (ii).

(c) If $s=3$, the only possible term is 
\begin{equation}
N^{a}s_{i}^{b}N^{c}s_{j}^{d}\xi^{e}\xi^{f}\xi^{g}\nabla_{e}\nabla_{f}\nabla_{g}R_{abcd}.
\end{equation}
Similarly, using Bianchi identity on $g,a,b$ indices, the resulting
two terms belong to case (i) and case (ii) respectively.

For the case (iv), if there are only contractions of $N^{a}$ with
derivative indices, the positivity of the boost weight of the component
forces $s=1$, i.e., the only allowed term is $\xi^{a}s_{i}^{b}\xi^{c}s_{j}^{d}N^{e}\nabla_{e}R_{abcd}$.
The Bianchi identity gives
\begin{align}
\xi^{a}s_{i}^{b}\xi^{c}s_{j}^{d}N^{e}\nabla_{e}R_{abcd}= & N^{a}s_{i}^{b}\xi^{c}s_{j}^{d}\xi^{e}\nabla_{e}R_{abcd}\nonumber \\
 & +\xi^{a}N^{b}\xi^{c}s_{j}^{d}s_{i}^{e}\nabla_{e}R_{abcd},
\end{align}
where the first term belongs to case (iii), and the second term belongs
to case (i).
\end{proof}

\section{Generalized Expansion in the Fixed Horizon Geometry}\label{sec:appendix=000020c}

On the fixed geometry structure, the Eqs. (118) and (139) of \cite{Hollands:2024vbe}
give the off-shell identity:
\begin{equation}
\delta E_{\xi\xi}\overset{\mathcal{H}}{=}-\left(\text{\thorn}-\kappa\right)\left(\delta\vartheta+\delta\Theta\right).\label{eq:off-shell=000020eom}
\end{equation}
While Eq. \eqref{eq:Curvature} gives $\delta R_{\xi\xi}\overset{\mathcal{H}}{=}-\left(\text{\thorn}-\kappa\right)\delta\vartheta$,
so that the on-shell equation of motion gives
\begin{equation}
\delta E_{\xi\xi}\overset{\mathcal{H}}{=}-\left(\text{\thorn}-\kappa\right)\delta\vartheta+\sum_{m=1}^{M-1}l^{2m}\delta H_{\xi\xi}^{\left(m\right)}+O\left(l^{2M}\right).\label{eq:on-shell=000020=000020eom}
\end{equation}
Comparing Eqs. \eqref{eq:off-shell=000020eom} and \eqref{eq:on-shell=000020=000020eom},
one has
\begin{equation}
\left(\text{\thorn}-\kappa\right)\delta\Theta\overset{\mathcal{H}}{=}-\sum_{m=1}^{M-1}l^{2m}\delta H_{\xi\xi}^{\left(m\right)}+O\left(l^{2M}\right).\label{eq:generalized=000020expansion}
\end{equation}
By Eq. \eqref{eq:higher=000020EOM},
\begin{equation}
H_{\xi\xi}^{\left(m\right)}\overset{\mathcal{H}}{=}P_{\xi abc}^{\left(m\right)}R_{\xi}^{\ abc}+2\xi^{a}\xi^{b}\nabla^{c}\nabla^{d}P_{acbd}^{\left(m\right)},
\end{equation}
For the first term, since $H_{\xi\xi}^{\left(m\right)}$ has boost
weight $+2$, while the component with positive boost weight vanishes
on stationary background, so that
\begin{align}
\delta\left(P_{\xi abc}^{\left(m\right)}R_{\xi}^{\ abc}\right)\overset{\mathcal{H}}{=} & 2h^{ik}h^{jl}\left(\delta P_{\xi i\xi j}^{\left(m\right)}R_{\xi kNl}+P_{\xi kNl}^{\left(m\right)}\delta R_{\xi i\xi j}\right)\nonumber \\
\overset{\mathcal{H}}{=} & \mathcal{N}_{\left(m\right)}^{ij}\delta R_{\xi i\xi j}\nonumber \\
\overset{\mathcal{H}}{=} & -\left(\text{\thorn}-\kappa\right)\left(\mathcal{N}_{\left(m\right)}^{ij}\delta K_{ij}\right),
\end{align}
where we have used that $\delta P_{\xi i\xi j}\overset{\mathcal{H}}{=}\mathcal{M}_{ij}^{kl}\delta R_{\xi k\xi l}$
on the second equality. For the second term, 
\begin{align}
\delta\left(\xi^{a}\xi^{b}\nabla^{c}\nabla^{d}P_{acbd}^{\left(m\right)}\right)\overset{\mathcal{H}}{=} & \left(\text{\thorn}-\kappa\right)\delta\left(\xi^{a}N^{c}\xi^{b}\nabla^{d}P_{acbd}^{\left(m\right)}\right)\nonumber \\
 & +\eth^{i}\delta\left(\xi^{a}s_{i}^{c}\xi^{b}\nabla^{d}P_{acbd}^{\left(m\right)}\right),
\end{align}
with 
\begin{align}
\delta\left(\xi^{a}s_{i}^{c}\xi^{b}\nabla^{d}P_{acbd}\right)\overset{\mathcal{H}}{=} & \left(\text{\thorn}-\kappa\right)\left(\delta P_{\xi i\xi N}-\eth^{j}\left(\mathcal{M}_{ij}^{kl}\delta K_{kl}\right)\right),\nonumber \\
\delta\left(\xi^{a}N^{c}\xi^{b}\nabla^{d}P_{acbd}^{\left(m\right)}\right)\overset{\mathcal{H}}{=} & \delta\mathcal{K}_{m}+O\left(l^{2M}\right),\nonumber \\
\delta P_{\xi i\xi N}^{\left(m\right)}\overset{\mathcal{H}}{=} & \delta\mathcal{K}_{m}+O\left(l^{2M}\right),
\end{align}
where we have used Corollary \eqref{cor:3} at second and third line.
So that
\[
\delta H_{\xi\xi}^{\left(m\right)}\overset{\mathcal{H}}{=}\left(\text{\thorn}-\kappa\right)\delta\mathcal{K}_{m},
\]
and Eq. \eqref{eq:generalized=000020expansion} reads that
\begin{equation}
\left(\text{\thorn}-\kappa\right)\left(\delta\Theta+\sum_{m=1}^{M-1}l^{2m}\delta\mathcal{K}_{m}\right)\overset{\mathcal{H}}{=}O\left(l^{2M}\right),
\end{equation}
which implies that 
\begin{equation}
\delta\Theta\overset{\mathcal{H}}{=}-\sum_{m=1}^{M-1}l^{2m}\delta\mathcal{K}_{m}+O\left(l^{2M}\right),
\end{equation}
by assuming that the perturbation settles down at late time. Thus
$\delta\Theta$ is locally constructed linearly in $\delta K_{ij}$
and its $\mathcal{H}$-tangential derivatives.

\clearpage
\onecolumngrid

\begin{center}
    {\large\bfseries Supplemental Material}
\end{center}

\section*{Quadratic order dynamical entropy of Einstein-Gauss-Bonnet gravity }

In this supplemental material, we will show how our prescription works,
for instance, on Einstein-Gauss-Bonnet gravity:
\begin{equation}
L=-2\Lambda+R+\lambda l^{2}L_{\text{GB}},
\end{equation}
where $\lambda$ is a dimensionless constant and $L_{\text{GB}}$
is the Euler density associated with the Gauss-Bonnet invariant:
\begin{equation}
L_{\text{GB}}=R^{2}-4R_{ab}R^{ab}+R_{abcd}R^{abcd}.
\end{equation}
This term is topological in $d=4$ dimensions, so we focus on $d\geq5$.
The equation of motion of this theory in the sense of EFT is given
by
\begin{align}
E_{ab} & =G_{ab}+\Lambda g_{ab}+\lambda l^{2}H_{ab}=O\left(l^{4}\right),\\
H_{ab} & =2\left(RR_{ab}-2R_{ac}R_{b}^{c}-2R^{cd}R_{acbd}+R_{a}^{\ cde}R_{bcde}\right)-\frac{1}{2}g_{ab}L_{\text{GB}},
\end{align}
and the HWZ entropy of this theory is given by the integral of the
sum of Eq. (89) and Eq. (99) of \cite{Hollands:2024vbe} by taking $\alpha_{1}=\lambda l^{2}$,
$\alpha_{2}=-4\lambda l^{2}$, and $\alpha_{3}=\lambda l^{2}$. Now
let us follow the prescription in our main text. For Einstein-Gauss-Bonnet
gravity, we have
\begin{equation}
P_{\text{GB}}^{abcd}=\frac{\partial L_{\text{GB}}}{\partial R_{abcd}}=2Rg^{a[c}g^{d]b}-4(g^{a[c}R^{d]b}-g^{b[c}R^{d]a})+2R^{abcd},
\end{equation}
so that 
\begin{align}
P_{\xi i\xi j}^{\text{GB}}\overset{\mathcal{H}}{=} & 2R_{\xi i\xi j}-2h_{ij}R_{\xi\xi},\quad P_{\xi N\xi i}^{\text{GB}}\overset{\mathcal{H}}{=}2R_{\xi N\xi i}+2R_{\xi i},\nonumber \\
P_{\xi\left(ij\right)N}^{\text{GB}}\overset{\mathcal{H}}{=} & 2R_{\xi\left(ij\right)N}+2R_{ij}+h_{ij}\left(2R_{\xi N}-R\right),\nonumber \\
P_{\xi ijk}^{\text{GB}}\overset{\mathcal{H}}{=} & 2R_{\xi ijk}+4h_{i[j}R_{k]\xi}.
\end{align}
As a consequence, the quadratic flux in our main text generated by
$L_{\text{GB}}$ is given by
\begin{align}
\delta^{2}\boldsymbol{\mathcal{R}}_{\text{GB}}\overset{\mathcal{H}}{=} & d\delta^{2}\boldsymbol{a}-8\boldsymbol{\epsilon}_{\mathcal{H}}\left(\delta^{2}\mathcal{R}_{1}+\delta^{2}\mathcal{R}_{2}+\delta^{2}\mathcal{R}_{3}\right)+O\left(l^{2}\right),\nonumber \\
\delta^{2}\mathcal{R}_{1}\overset{\mathcal{H}}{=} & 4h^{ij}\delta R_{\xi N\xi i}\left(\eth_{j}\delta\vartheta-\eth^{k}\delta K_{jk}\right),\nonumber \\
\delta^{2}\mathcal{R}_{2}\overset{\mathcal{H}}{=} & 2\left(\delta K^{ij}-h^{ij}\delta\vartheta\right)\left[\eth_{i}\left(\eth_{j}\delta\vartheta-\eth^{k}\delta K_{jk}\right)-\kappa\overline{K}_{ki}\delta K_{j}^{k}-\delta\left(\text{\thorn}R_{\xi ijN}\right)\right],\nonumber \\
\delta^{2}\mathcal{R}_{3}\overset{\mathcal{H}}{=} & 2\delta R_{\xi}^{\ ijk}\eth_{k}\delta K_{ij}-\delta\left(\text{\thorn}P_{\xi ijN}^{\text{GB}}\right)\delta K^{ij}+P_{\xi ijN}^{\text{GB}}\left(\delta K^{ik}\delta K_{k}^{j}-\delta\vartheta\delta K^{ij}\right),\nonumber \\
\boldsymbol{a}\overset{\mathcal{H}}{=} & 8\left[2R_{\xi N\xi i}\beta^{i}+\left(K_{ij}-h_{ij}\vartheta\right)T^{ij}\right]\iota_{\xi}\boldsymbol{\epsilon}_{\mathcal{H}}+8R_{\ \xi j\xi}^{i}\beta^{j}\iota_{s_{i}}\boldsymbol{\epsilon}_{\mathcal{H}},
\end{align}
where
\begin{equation}
T_{ij}=\eth_{i}\beta_{j}+\kappa\overline{K}_{ij}-R_{\xi ijN},
\end{equation}
and we have used the property $\nabla_{d}P^{abcd}=0$ for Lovelock
gravity and the on-shell condition $R_{\xi\xi},R_{\xi i}=O\left(l^{2}\right)$.
Moreover, according to the components of Riemann curvature labeled
in our appendix A, we have
\begin{align}
\delta R_{\xi ijk}\overset{\mathcal{H}}{=} & \eth_{k}\delta K_{ij}-\eth_{j}\delta K_{ik},\nonumber \\
\delta R_{\xi N\xi i}\overset{\mathcal{H}}{=} & \eth^{j}\delta K_{ij}-\eth_{i}\delta\vartheta-\delta R_{\xi i},
\end{align}
and on stationary background, we have $R_{\xi iNj}\overset{\mathcal{H}}{=}-\left(\text{\thorn}+\kappa\right)\overline{K}_{ij}$,
so we conclude that the total quadratic flux is given by
\begin{align}
\delta^{2}\boldsymbol{\mathcal{R}}\overset{\mathcal{H}}{=} & d\delta^{2}\left(\lambda l^{2}\boldsymbol{a}\right)+4\boldsymbol{\epsilon}_{\mathcal{H}}\left(\delta K_{ij}\delta K^{ij}-\left(\delta\vartheta\right)^{2}\right)\nonumber \\
 & +16\lambda l^{2}\boldsymbol{\epsilon}_{\mathcal{H}}\left[2\left(\eth_{i}\delta\vartheta-\eth^{j}\delta K_{ij}\right)\left(\eth^{i}\delta\vartheta-\eth_{k}\delta K^{ik}\right)-\left(\eth_{k}\delta K_{ij}-\eth_{j}\delta K_{ik}\right)\eth^{k}\delta K^{ij}\right]\nonumber \\
 & -8\lambda l^{2}\boldsymbol{\epsilon}_{\mathcal{H}}\delta K^{ij}\left[2\eth_{i}\left(\eth_{j}\delta\vartheta-\eth^{k}\delta K_{jk}\right)-2h^{kl}\delta\left(\text{\thorn}R_{ikjl}\right)+\delta K_{j}^{k}\left(2R_{ik}+h_{ik}\left(2R_{\xi N}-R\right)\right)\right]\nonumber \\
 & +8\lambda l^{2}\boldsymbol{\epsilon}_{\mathcal{H}}\delta\vartheta\left[2\eth_{i}\left(\eth^{i}\delta\vartheta-\eth_{j}\delta K^{ij}\right)-h^{ik}h^{jl}\delta\left(\text{\thorn}R_{ijkl}\right)+\left(2R_{ij}+h_{ij}\left(2R_{\xi N}-R\right)\right)\delta K^{ij}\right]\nonumber \\
 & +O\left(l^{4}\right),\label{eq:flux-1}
\end{align}
where the second term comes form the contribution of general relativity
part, and we use that $\text{\thorn}\overline{K}_{ij}\overset{\mathcal{H}}{=}0$
on stationary background. According to Bianchi identity, we have
\begin{align}
\delta\left(\text{\thorn}R_{ijkl}\right)\overset{\mathcal{H}}{=} & \delta\left(s_{i}^{a}s_{j}^{b}s_{k}^{c}s_{l}^{d}\xi^{e}\nabla_{e}R_{abcd}\right)\nonumber \\
= & -\delta\left[s_{i}^{a}s_{j}^{b}s_{k}^{c}s_{l}^{d}\xi^{e}\left(\nabla_{a}R_{becd}+\nabla_{b}R_{eacd}\right)\right]\nonumber \\
\overset{\mathcal{H}}{=} & -2\eth_{[i}\delta R_{j]\xi kl}+2\delta K_{[i}^{m}R_{j]mkl}+2\delta R_{\xi l\xi[j}\overline{K}_{i]k}-2\delta R_{\xi k\xi[j}\overline{K}_{i]l}\nonumber \\
 & +2R_{Nl\xi[j}\delta K_{i]k}-2R_{Nk\xi[j}\delta K_{i]l}.
\end{align}
With the components of Riemann curvature in appendix A on stationary
background and first order perturbation:
\begin{align}
\delta R_{\xi ijk}\overset{\mathcal{H}}{=} & \eth_{k}\delta K_{ij}-\eth_{j}\delta K_{ik},\nonumber \\
\delta R_{\xi i\xi j}\overset{\mathcal{H}}{=} & -\left(\text{\thorn}-\kappa\right)\delta K_{ij},\nonumber \\
R_{\xi iNj}\overset{\mathcal{H}}{=} & -\kappa\overline{K}_{ij},
\end{align}
we can express $\delta\left(\text{\thorn}R_{ijkl}\right)$ in terms
of $\delta K_{ij}$ and its $\mathcal{H}$-tangential derivatives
with coefficients determined by the stationary background:
\begin{equation}
\delta\left(\text{\thorn}R_{ijkl}\right)\overset{\mathcal{H}}{=}-2\eth_{i}\eth_{[k}\delta K_{l]j}+2\eth_{j}\eth_{[k}\delta K_{l]i}+2\delta K_{[i}^{m}R_{j]mkl}-2\text{\thorn}\delta K_{l[j}\overline{K}_{i]k}+2\text{\thorn}\delta K_{k[j}\overline{K}_{i]l}.\label{eq:Riem}
\end{equation}
Putting Eqs. \eqref{eq:flux-1} and \eqref{eq:Riem} together, we
have
\begin{align}
\delta^{2}\boldsymbol{\mathcal{R}}\overset{\mathcal{H}}{=} & d\delta^{2}\left(\lambda l^{2}\boldsymbol{a}\right)+4\boldsymbol{\epsilon}_{\mathcal{H}}\left(\delta K_{ij}\delta K^{ij}-\left(\delta\vartheta\right)^{2}\right)\nonumber \\
 & +16\lambda l^{2}\boldsymbol{\epsilon}_{\mathcal{H}}\eth_{i}\left[2\left(h^{ij}\delta\vartheta-\delta K^{ij}\right)\left(\eth_{j}\delta\vartheta-\eth^{k}\delta K_{jk}\right)-2\delta K_{jk}\eth^{[i}\delta K^{j]k}\right]\nonumber \\
 & +8\lambda l^{2}\boldsymbol{\epsilon}_{\mathcal{H}}\text{\thorn}\left[\left(\overline{\vartheta}h^{ij}-2\overline{K}^{ij}\right)\left(\delta\vartheta\delta K_{ij}-\delta K_{i}^{k}\delta K_{jk}\right)\right]\nonumber \\
 & -8\lambda l^{2}\boldsymbol{\epsilon}_{\mathcal{H}}\delta K_{ij}\left[2R^{ikjl}\delta K_{kl}+\left(4R^{ik}+4\kappa\overline{K}^{ik}+h^{ik}\left(2R_{\xi N}-R\right)\right)\left(\delta K_{k}^{j}-h_{k}^{j}\delta\vartheta\right)\right]\nonumber \\
 & +O\left(l^{4}\right).
\end{align}
After integration by parts, we find that
\begin{align}
\delta^{2}\boldsymbol{\mathcal{R}}\overset{\mathcal{H}}{=} & d\delta^{2}\left[\lambda l^{2}\left(\boldsymbol{a}+\boldsymbol{b}\right)\right]+4\boldsymbol{\epsilon}_{\mathcal{H}}\left(\delta K_{ij}\delta K^{ij}-\left(\delta\vartheta\right)^{2}\right)\nonumber \\
 & -8\lambda l^{2}\boldsymbol{\epsilon}_{\mathcal{H}}\delta K_{ij}\left[2R^{ikjl}\delta K_{kl}+\left(4R^{ik}+4\kappa\overline{K}^{ik}+h^{ik}\left(2R_{\xi N}-R\right)\right)\left(\delta K_{k}^{j}-h_{k}^{j}\delta\vartheta\right)\right]\nonumber \\
 & +O\left(l^{4}\right),\label{eq:flux}
\end{align}
where
\begin{align}
\boldsymbol{b}= & 4\left(\overline{\vartheta}h^{ij}-2\overline{K}^{ij}\right)\left(\vartheta K_{ij}-K_{i}^{k}K_{jk}\right)\iota_{\xi}\boldsymbol{\epsilon}_{\mathcal{H}}\nonumber \\
 & +16\left[\left(h^{ij}\vartheta-K^{ij}\right)\left(\eth_{j}\vartheta-\eth^{k}K_{jk}\right)-K_{jk}\eth^{[i}K^{j]k}\right]\iota_{s_{i}}\boldsymbol{\epsilon}_{\mathcal{H}}
\end{align}
Note that $\delta R_{\xi\xi}\overset{\mathcal{H}}{=}-\left(\text{\thorn}-\kappa\right)\delta\vartheta$,
and since
\begin{align}
\delta H_{\xi\xi}\overset{\mathcal{H}}{=} & 2\delta\left(RR_{\xi\xi}-2R_{\xi c}R_{\xi}^{c}-2R^{cd}R_{\xi c\xi d}+R_{\xi}^{\ cde}R_{\xi cde}\right)\nonumber \\
\overset{\mathcal{H}}{=} & 2\left(R-4R_{\xi N}-2R_{\xi N\xi N}\right)\delta R_{\xi\xi}+4\left(-R^{ij}+2h^{ik}h^{jl}R_{\xi kNl}\right)\delta R_{\xi i\xi j}\nonumber \\
\overset{\mathcal{H}}{=} & -2\left(R-4R_{\xi N}-2R_{\xi N\xi N}\right)\left(\text{\thorn}-\kappa\right)\delta\vartheta-4\left(-R^{ij}+2h^{ik}h^{jl}R_{\xi kNl}\right)\left(\text{\thorn}-\kappa\right)\delta K_{ij}\nonumber \\
\overset{\mathcal{H}}{=} & -\left(\text{\thorn}-\kappa\right)\left[2\left(R-4R_{\xi N}-2R_{\xi N\xi N}\right)\delta\vartheta+4\left(-R^{ij}+2h^{ik}h^{jl}R_{\xi kNl}\right)\delta K_{ij}\right],
\end{align}
so the $\xi\xi$ component of equation of motion is given by
\begin{equation}
\delta E_{\xi\xi}\overset{\mathcal{H}}{=}-\left(\text{\thorn}-\kappa\right)\left\{ \delta\vartheta+2\lambda l^{2}\left[\left(R-4R_{\xi N}-2R_{\xi N\xi N}\right)\delta\vartheta+2\left(-R^{ij}+2h^{ik}h^{jl}R_{\xi kNl}\right)\delta K_{ij}\right]\right\} .
\end{equation}
Suppose that all perturbations settle down at late time, then it indicates
that
\begin{equation}
\delta\vartheta\overset{\mathcal{H}}{=}-2\lambda l^{2}\left[\left(R-4R_{\xi N}-2R_{\xi N\xi N}\right)\delta\vartheta+2\left(-R^{ij}+2h^{ik}h^{jl}R_{\xi kNl}\right)\delta K_{ij}\right].
\end{equation}
Substituting back to Eq. \eqref{eq:flux}, the quadratic flux finally takes
the form
\begin{align}
\delta^{2}\boldsymbol{\mathcal{R}}\overset{\mathcal{H}}{=} & d\delta^{2}\left[\lambda l^{2}\left(\boldsymbol{a}+\boldsymbol{b}\right)\right]+4\boldsymbol{\epsilon}_{\mathcal{H}}\delta\mathcal{K}_{ij}\delta\mathcal{K}^{ij}+O\left(l^{4}\right),\nonumber \\
\mathcal{K}_{ij}= & K_{ij}-\lambda l^{2}\left[2R_{ikjl}K^{kl}+K_{(i}^{k}\left(4R_{j)k}+4\kappa\overline{K}_{j)k}+h_{j)k}\left(2R_{\xi N}-R\right)\right)\right],
\end{align}
and the quadratic order dynamical entropy for Einstein-Gauss-Bonnet
theory is given by
\begin{equation}
S^{\text{EGB}}\left[\mathcal{C}\right]=\int_{\mathcal{C}}\left[\boldsymbol{S}_{\text{HWZ}}^{\text{EGB}}-\frac{2\pi}{\kappa}\lambda l^{2}\left(\boldsymbol{a}+\boldsymbol{b}\right)\right].
\end{equation}
\end{document}